\documentclass[twocolumn]{aastex631}
\usepackage{apjfonts, natbib}
\usepackage{mathtools}

\usepackage{hyperref}
\defcitealias{Embers2025}{Paper I}

\begin{document}

\title{Embers of Active Galactic Nuclei: Ubiquitous Luminous Infrared Echoes from Tidal Disruption Events with Quasiperiodic Eruptions}

\author[0000-0002-7152-3621]{Ning Jiang}
\email{jnac@ustc.edu.cn}
\affiliation{Department of Astronomy, University of Science and Technology of China, Hefei 230026, People’s Republic of China}
\affiliation{School of Astronomy and Space Sciences, University of Science and Technology of China, Hefei 230026, People’s Republic of China}

\author[0009-0003-2707-3840]{Rongzhen He}
\affiliation{Department of Astronomy, University of Science and Technology of China, Hefei 230026, People’s Republic of China}
\affiliation{School of Astronomy and Space Sciences, University of Science and Technology of China, Hefei 230026, People’s Republic of China}

\author[0009-0006-8112-0187]{Mingxin Wu}
\affiliation{Department of Astronomy, University of Science and Technology of China, Hefei 230026, People’s Republic of China}
\affiliation{School of Astronomy and Space Sciences, University of Science and Technology of China, Hefei 230026, People’s Republic of China}

\author[0000-0001-9608-009X]{Zhen Pan}
\affiliation{Tsung-Dao Lee Institute, Shanghai Jiao-Tong University, Shanghai, 520 Shengrong Road, 201210, People’s Republic of China}
\affiliation{School of Physics \& Astronomy, Shanghai Jiao-Tong University, Shanghai, 800 Dongchuan Road, 200240, People’s Republic of China}

\author[0000-0003-3824-9496]{Jiazheng Zhu}
\affiliation{Department of Astronomy, University of Science and Technology of China, Hefei 230026, People’s Republic of China}
\affiliation{School of Astronomy and Space Sciences, University of Science and Technology of China, Hefei 230026, People’s Republic of China}

\author[0000-0001-7689-6382]{Shifeng Huang}
\affiliation{Department of Astronomy, University of Science and Technology of China, Hefei 230026, People’s Republic of China}
\affiliation{School of Astronomy and Space Sciences, University of Science and Technology of China, Hefei 230026, People’s Republic of China}

\begin{abstract}

X-ray Quasiperiodic eruptions (QPEs) are increasingly linked to tidal disruption events (TDEs). Of the 13 known QPEs, eight are associated with TDEs or TDE candidates, and the four most recently appeared ones all emerged two to five years after their TDE peaks, during the late declining or plateau phases. Using time-resolved WISE/NEOWISE photometry, we detect luminous infrared (IR) echoes in all four systems. The effective dust covering factors, defined as the ratios of the peak IR luminosities to the peak optical/UV blackbody luminosities, span $f_{\rm dust}\simeq 0.08$--$0.64$, an order of magnitude or more above the values typical of optical TDEs ($\lesssim 0.01$). In particular, the echoes of AT2019qiz and Ansky were still rising more than four years after their optical peaks, placing the dust at $R \gtrsim 1.3$~pc, well beyond the sublimation radius. The high inferred dust covering factors are consistent with reprocessing by remnant torus of active galactic nuclei (AGNs), while the prolonged IR rises in AT2019qiz and Ansky make these two systems the strongest candidates for a receding torus. Together with the high incidence ($\sim$70\%)  of extended emission-line regions in QPE hosts, these findings support the scenario of Jiang \& Pan (2025), in which QPEs emerge from TDEs occurring shortly after an AGN has faded. Accounting for the limited temporal coverage of the IR survey, the intrinsic fraction of TDE--QPE systems with luminous IR echoes could reach $4/5$. TDEs with luminous IR echoes are therefore the most promising targets for QPE searches and warrant multi-year X-ray monitoring.

\end{abstract}



\section{Introduction} \label{sec:intro}

First identified only a few years ago \citep{Miniutti2019GSN069}, X-ray quasi-periodic eruptions (QPEs) are a nascent class of transient phenomena associated with supermassive black holes (SMBHs), manifesting as recurrent soft X-ray flares from galaxy nuclei with recurrence times of hours to days. Individual eruptions last from tens of minutes to over a day, during which the X-ray count rate rises by more than an order of magnitude above the quiescent level. To date, only 13 QPE sources have been discovered (see \citealt{Wevers2026} for a comprehensive review). A pivotal breakthrough came with the detection of QPEs in the aftermath of the well-established optical tidal disruption event (TDE) AT2019qiz~\citep{Nicholl2024Natur}, which definitively links at least a subset of QPEs to TDEs. Earlier hints of this connection had already emerged from the prototypical source GSN069, which displays TDE-like signatures in both its long-term X-ray evolution~\citep{Shu2018} and its anomalously nitrogen-enriched gas~\citep{Sheng2021} as well as in other systems such as AT2019vcb~\citep{Quintin2023}, XMMSL1J024916.6-041244~\citep{Chakraborty2021}.
These observational links, together with the characteristic alternating long–short pattern in QPE timing, have crystallized into the so-called "EMRI+TDE=QPE" scenario~\citep{Linial2023}. In this framework, an extreme mass-ratio inspiral (EMRI) traverses the thin accretion disk—formed in the aftermath of the TDE—twice per orbit. Each passage shocks the disk and expels optically thick gas clouds out of the midplane, thereby naturally giving rise to the observed QPE flares. Consequently, QPEs may well represent the long-sought electromagnetic counterparts of EMRIs, which are prime targets for future space-based millihertz gravitational-wave observatories such as LISA, Tianqin, and Taiji~\citep{Chen2026,Witzany2026}. In turn, they afford a unique and unprecedented opportunity to dynamically measure SMBH masses beyond the Milky Way for the first time~\citep{Xian2021,Zhou2024a,Zhou2024b,Zhou:2024vwj,Zhou2025,Chakraborty2025b}.

Motivated by the TDE--QPE connection and characteristic QPE timing behavior~\citep{Zhou2024a,Zhou2024b}, \citet{Embers2025} (hereafter \citetalias{Embers2025}) proposed a unified scenario in which QPEs arise from TDEs involving SMBHs shortly after an AGN fades. Previous AGN activity can boost  the population of EMRIs on quasi-circular orbits \citep{Pan2021prd,Pan2021b} and possibly the TDE rate. Following AGN shutdown, a TDE forms a transient accretion disk that interacts with an inclined EMRI, producing the observed QPEs. A key support for this scenario is that QPE host galaxies commonly exhibit extended emission-line regions (EELRs), whose line ratios require a nonstellar ionizing continuum and whose projected extents can reach tens of kiloparsecs~\citep{Wevers2024-QPE,Wevers2026}. As these regions respond to nuclear radiation on long light-travel timescales, their ionization state indicates substantially higher nuclear luminosity in the recent past. The EELRs therefore provide a fossil record of powerful past nuclear activity and, in the framework of \citetalias{Embers2025}, are naturally interpreted as relics of the former AGN phase.

However, EELRs do not uniquely imply a preceding AGN phase. They can also arise naturally if the TDE rate is sufficiently high, as repeated TDEs can inject substantial amounts of energy and ionizing radiation into the surrounding interstellar medium. \citet{Wevers2024-TDE} inferred that a TDE rate of $10^{-3}$--$10^{-2} \ \rm yr^{-1}$ could be sufficient to produce the observed EELRs, which have characteristic spatial scales of $\sim$100--250 light-years at the redshifts of their host galaxies. \citet{Mummery2025} further explored this possibility by considering the late-time plateau phase of TDE accretion disks, which is expected to persist for at least a decade based on observations and can, in principle, sustain significant ionizing emission for hundreds of years. Such a scenario is particularly plausible in galaxies with intrinsically high TDE rates. Therefore, whether the EELRs are ionized by past AGN activity or by an elevated TDE rate remains controversial.

To resolve this ambiguity, we argue that infrared (IR) echoes~\citep{Lu2016,Jiang2016} from the circumnuclear dust surrounding TDEs provide an independent diagnostic of recently faded AGNs. Taking AT2019qiz, the first unambiguous TDE--QPE association, as a case study, we show that, in addition to its characteristic EELR~\citep{Xiong2025}, it also exhibits a remarkably strong and slowly rising IR echo, indicative of a receding dusty torus~\citep{Wu2025}. Both EELRs and dusty torus are canonical AGN structures that can persist for some time after the cessation of AGN activity, thereby serving as fossil remnants of a former active phase.

In this paper, building upon \citetalias{Embers2025}, we update the observational results of QPEs, particularly their associations with TDEs, EELRs, and IR echoes. Since the writing of \citetalias{Embers2025}, the number of QPEs has increased from 9 to 13. Furthermore, we include the detection of IR echoes as independent indicators of AGN activity, which is absent in \citetalias{Embers2025}. We assume a cosmology with $H_0 = 70\,\mathrm{km\,s^{-1}\,Mpc^{-1}}$,
$\Omega_{\mathrm{m}} = 0.3$, and $\Omega_{\Lambda} = 0.7$.

\begin{figure*}
\centering
\begin{minipage}{0.95\textwidth}
\includegraphics[width=1.0\textwidth]{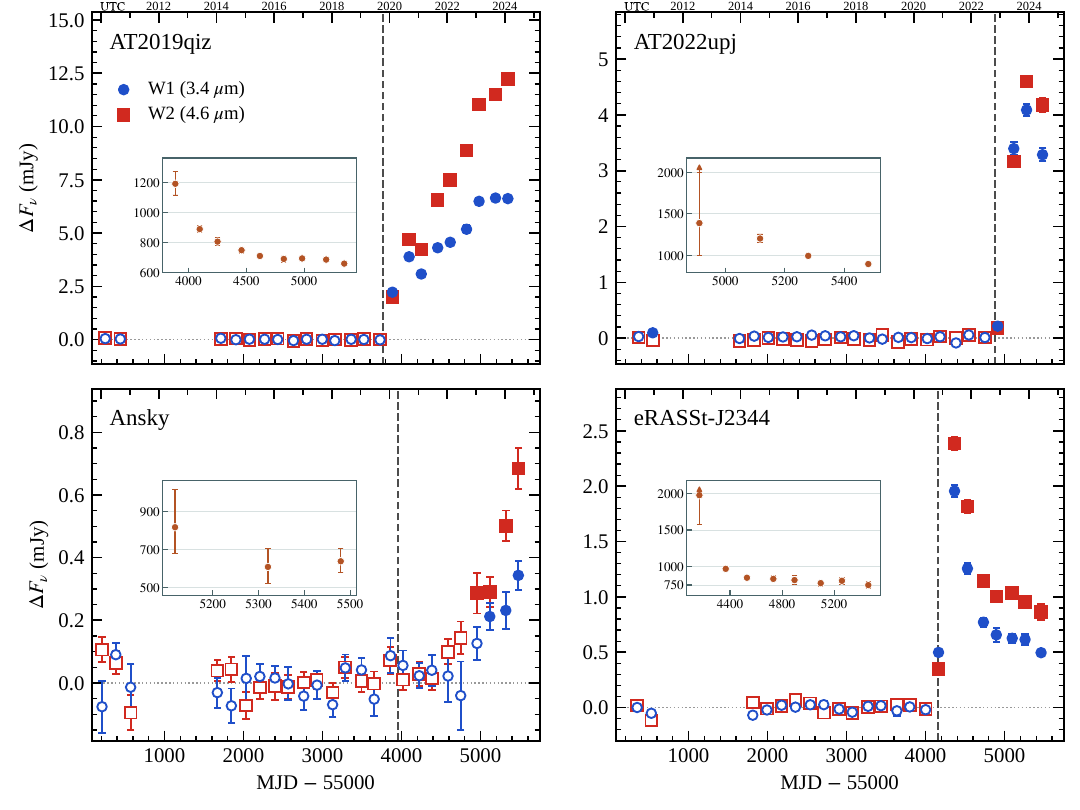}
\end{minipage}
\caption{WISE W1 (3.4\,$\mu$m; blue circles) and W2 (4.6\,$\mu$m; red squares) difference-flux light curves of the four TDE--QPE systems with detected IR echoes: AT2019qiz, AT2022upj, Ansky, and eRASSt-J2344. Filled and open symbols denote epochs with and without significant detections (S/N $>3$) in both bands, respectively. The vertical dashed line in each panel marks the optical peak of the TDE, and the dotted horizontal line indicates zero difference flux. The inset in each panel shows the evolution of the dust color temperature (K) inferred from the difference-flux ratio at epochs with \(\mathrm{S/N}\geq3\) in both bands after optical peak. Upward arrows indicate that the upper end of the \(1\sigma\) temperature interval extends beyond the adopted cutoff of 2000 K.}
\label{QPEecho}
\end{figure*}

\begin{deluxetable*}{lllcccccl}
\label{sample}
\tablenum{1}
\tablecaption{The basic informations of QPEs and their associations with TDE and recently faded AGN  \label{tab:QPEsample}}
\tablewidth{1pt}
\tablehead{
\colhead{Source}  &  \colhead{Redshift} & \colhead{$\log_{10}(M_\bullet/M_\odot)$ } & $T_{\rm QPE}$ & \colhead{TDE} & $T_{\rm TDE}$ & \colhead{EELR} &  \colhead{IR echo} & \colhead{References} }
\decimalcolnumbers
\startdata
RXJ1301  & 0.0237   & $6.65\pm 0.42$          & 2000 & Yes?& 1991? & Yes & No  & 1,4,21  \\
J0249	 & 0.0186   & $5.29\pm0.55$           & 2006 & Yes & 1991-2004 & Yes & No  & 1,11 \\
GSN~069  & 0.0182   & $5.99\pm0.5$            & 2018 & Yes & 1994-2010 & Yes & No  & 1,4,5,6 \\
eRO-QPE1 & 0.0505   & $5.78\pm0.55$           & 2020 & ?   &  ...  & No  & No  & 1,4,9 \\
eRO-QPE2 & 0.0175   & $4.96\pm0.54$           & 2020 & ?   &  ...  & Yes & No  & 1,4,9 \\
eRO-QPE3 & 0.024    & $5.1\pm0.55$            & 2020 & ?   &  ...  & No  & No  & 3,4 \\
eRO-QPE4 & 0.0437   & $7.24^{+0.32}_{-0.12}$  & 2021 & ?   &  ...  & Yes & No  & 3 \\
eRO-QPE5 & 0.1155   & $7.36^{+0.46}_{-0.62}$  & 2021 & ?   &  ...  & Yes & No  & 10 \\
AT~2019vcb & 0.089  & $6.03\pm0.39$           & 2020 & Yes & 2019  & No  & No  & 2,12,13 \\
AT~2019qiz & 0.0151 & $6.48\pm0.33$           & 2023 & Yes & 2019  & Yes & Yes & 2,7,8,20 \\
AT2022upj & 0.054   & $6.00^{+0.56}_{-0.36}$  & 2024 & Yes & 2022  & No  & Yes & 14,15 \\
Ansky &   0.024     & $6.42\pm0.57$           & 2024 & Yes & 2020  & Yes & Yes & 16,17 \\
eRASSt-J2344 & 0.10 & $7.2\pm0.2$  & 2025 & Yes & 2021  & Yes & Yes & 18,19 \\
\enddata
\tablecomments{
Columns (1)-(3): the name, redshift and black hole mass in units of $\log_{10}(M_\bullet/M_\odot)$ of the QPE sources. Column (4): The year when the QPE was first detected. Columns (5): Whether or not the QPE is associated with a TDE. Here "?" means that there is no clear evidence yet, but this may be due to a lack of sufficient observations. (6): The year when the TDE occurs. (7): Whether or not the QPE is associated with an EELR. Column (8): Whether or not an IR echo is detected. Column (9): Related references: 1~\citep{Wevers2022}; 2~\citep{Yao2023}; 3~\citep{Arcodia2024}; 4~\citep{Wevers2024-QPE}; 5~\citep{Shu2018}; 6~\citep{Sheng2021}; 7~\citep{Nicholl2024Natur}; 8~\citep{Xiong2025}; 9~\citep{Arcodia2021}; 10~\citep{Arcodia2025}; 11~\citep{Chakraborty2021}; 12~\citep{Quintin2023}; 13~\citep{Bykov2025}; 14~\citep{Newsome2024}; 15~\citep{Chakraborty2025}; 16~\citep{Her2025}; 17~\citep{Zhu2025}; 18~\citep{Baldini2026}, 19~\citep{Homan2023}, 20~\citep{Wu2025}, 21~\citep{Giustini2024}.}
\end{deluxetable*}

\section{QPE Sample}
\label{sec:data}

\subsection{EELR Detection}
At the time of writing, 13 QPEs are known, and together they constitute the sample analyzed in this paper. Their basic properties are compiled in~\citet{Wevers2026}, and those relevant to our analysis are listed in Table~\ref{sample}. Compared with the sample of~\citet{Embers2025}, four new sources have been added: eRO-QPE5~\citep{Arcodia2025}, AT2022upj~\citep{Chakraborty2025}, ZTF19acnskyy/Ansky~\citep{Her2025}, and eRASSt-J2344~\citep{Baldini2026}.

A major observational advance over the past year is that the host galaxies of all known QPEs have now been observed with integral field spectroscopy, mostly with the Multi Unit Spectroscopic Explorer (MUSE) on the Very Large Telescope (VLT), which places firm constraints on the presence of EELRs in each source. Remarkably, EELRs are detected in 9 of the 13 sources, confirming their high incidence ($\sim$70\%) in QPE host galaxies~\citep{Wevers2026}.

\subsection{Associations with TDEs}

The QPEs in Table~\ref{sample} are ordered by the year of their first detected flare. Apart from the five eROSITA-discovered sources (eRO-QPE1 through eRO-QPE5), all eight remaining QPEs are associated with a known TDE or TDE candidate. AT2019vcb~\citep{Quintin2023}, AT2019qiz~\citep{Nicholl2020,Short2023}, and AT2022upj~\citep{Newsome2024,Chakraborty2025} are spectroscopically classified optical TDEs. J0249~\citep{Chakraborty2021}, GSN~069~\citep{Shu2018}, and eRASSt-J2344~\citep{Homan2023} are classical X-ray TDEs with large-amplitude soft X-ray flares, although eRASSt-J2344 also shows a coincident optical flare. Ansky was initially reported as a turn-on AGN~\citep{Sanchez2024,Her2025}, but its featureless UV spectrum with an extremely steep slope favors a TDE~\citep{Zhu2025}, as does the anomalously high nitrogen abundance inferred from its X-ray spectrum~\citep{Wu2026}. We thus regard Ansky as a robust TDE.  The TDE origin of RXJ1301 is less certain. Its relatively low-amplitude X-ray variability \citep{Giustini2024} provides no clear evidence for a TDE, whereas its poststarburst host \citep{Dewangan2000}, a galaxy type in which TDEs are strongly overrepresented \citep{French2016}, lends some support to a TDE origin. We therefore tentatively regard it as a TDE candidate and mark it as ``?'' in Table~\ref{sample}.\footnote{RXJ1301 was not treated as a TDE candidate in
\citetalias{Embers2025}, as the poststarburst nature of its host galaxy had not been considered there. Here we take this into account as additional evidence supporting a TDE origin.}

\section{IR echoes}

\subsection{IR echo detection}

The IR echo of a TDE is produced inevitably as long as the environment on parsec scales around the SMBH is dusty~\citep{Lu2016}. Since the initial detection of the IR echo from TDE ASASSN-14li~\citep{Jiang2016}, the study of such echoes over the past decade (e.g., \citealt{Jiang2021,vV2021}) has relied largely on archival data from the Wide-field Infrared Survey Explorer (WISE; \citealt{Wright2010}). WISE conducted an all-sky imaging survey between 2010 February and  August, using four broad mid-infrared bandpasses centered at 3.4, 4.6, 12, and 22~$\mu$m (labeled W1–W4). After the solid hydrogen cryogen for the W3 and W4 detectors was depleted, the satellite was placed into hibernation in 2011 February. It was later reactivated in 2013 October as the Near-Earth Object WISE Reactivation mission (NEOWISE-R; \citealt{Mainzer2014}), using only the W1 and W2 filters to search for potentially hazardous asteroids until 2024 July. The survey revisits a given sky area roughly every six months, and within each epoch, an average of 12 individual exposures are coadded to produce a single image.

Following \citet{Jiang2021}, we base our photometric analysis on the time-resolved WISE/NEOWISE coadds. These coadds are generated by stacking the individual exposures acquired over approximately one-day intervals, producing a single coadd per band per epoch, i.e., one observation every six months at any given position on the sky \citep{Meisner2018}. This dataset is thus particularly well suited for investigating long-term mid-IR variability~\citep{De2026}. To detect flux changes, we applied HOTPANTS (\citealt{Becker2015})~\footnote{https://github.com/acbecker/hotpants} for PSF-matched image subtraction. We constructed the reference image by averaging the first four epoch images. Note that difference imaging techniques have also been applied to the same dataset in previous TDE studies, either to detect the mid-IR echoes of known optical TDEs~\citep{Jiang2021} or to
search for new TDEs~\citep{Panagiotou2023, Masterson2024}. We then performed PSF photometry on the resulting difference images, adopting the specialised PSF models constructed for the coadds (\citealt{Meisner2019})~\footnote{https://github.com/legacysurvey/unwise\_psf} as fundamental models and refining them using field stars where needed.

Our analysis has identified IR echoes in four QPE sources: AT2019qiz, AT2022upj, Ansky, and eRASSt-J2344 (see their light curves in Figure~\ref{QPEecho}). No significant IR echoes were detected in the remaining nine sources, whose light curves are shown in Appendix Figure~\ref{QPEnoecho}.

\subsection{Dust Properties of the IR Echoes}
\label{dustprop}

To characterize the dust responsible for the echoes, we model the difference-flux photometry shown in Figure~\ref{QPEecho} epoch by epoch. Because the two-band photometry at each epoch can constrain at most a single thermal component, we attribute the mid-IR emission to an optically thin ensemble of silicate grains with an effective temperature, $T_{\rm dust}$, adopting the same grain model as \citet{Jiang2021}. The observed flux density of the echo at frequency $\nu$ is then given by
\begin{equation}
f_{\nu} =
\frac{1}{4\pi D_L^2}
\int_{a_{\min}}^{a_{\max}}
N(a)\,4\pi a^2 Q_{\nu}(a)\,\pi B_{\nu}(T_{\rm dust})\,\mathrm{d}a ,
\label{eq:dust_flux}
\end{equation} 
where $D_L$ is the luminosity distance, $B_\nu$ is the Planck function,
and $Q_\nu(a)$ is the absorption efficiency of astronomical silicate
for a grain of radius $a$, taken from \citet{Draine1984}. The grain
radius follow the power-law distribution $N(a) \propto a^{-3.5}$ of
\citet{Mathis1977}, truncated at $a_{\rm min} = 0.01\,\mu$m and
$a_{\rm max} = 10\,\mu$m.

For each epoch with significant detections in both W1 and W2, the fit yields $T_{\rm dust}$ and the normalization, from which we derive the
dust luminosity, $L_{\rm dust}$, by integrating the best-fitting rest-frame spectrum over $0.0316$--$1000\mu$m. In our fiducial
estimates, we do not subtract the long-wavelength tail of the optical/UV (OUV) blackbody that may extend into the WISE bands. This contribution is negligible, particularly for the peak IR luminosities adopted below, because the IR peaks lag the optical peaks substantially, when the OUV emission has faded considerably whereas the IR emission is near its maximum.

\begin{figure*}
\centering
\begin{minipage}{0.9\textwidth}
\includegraphics[width=1.0\textwidth]{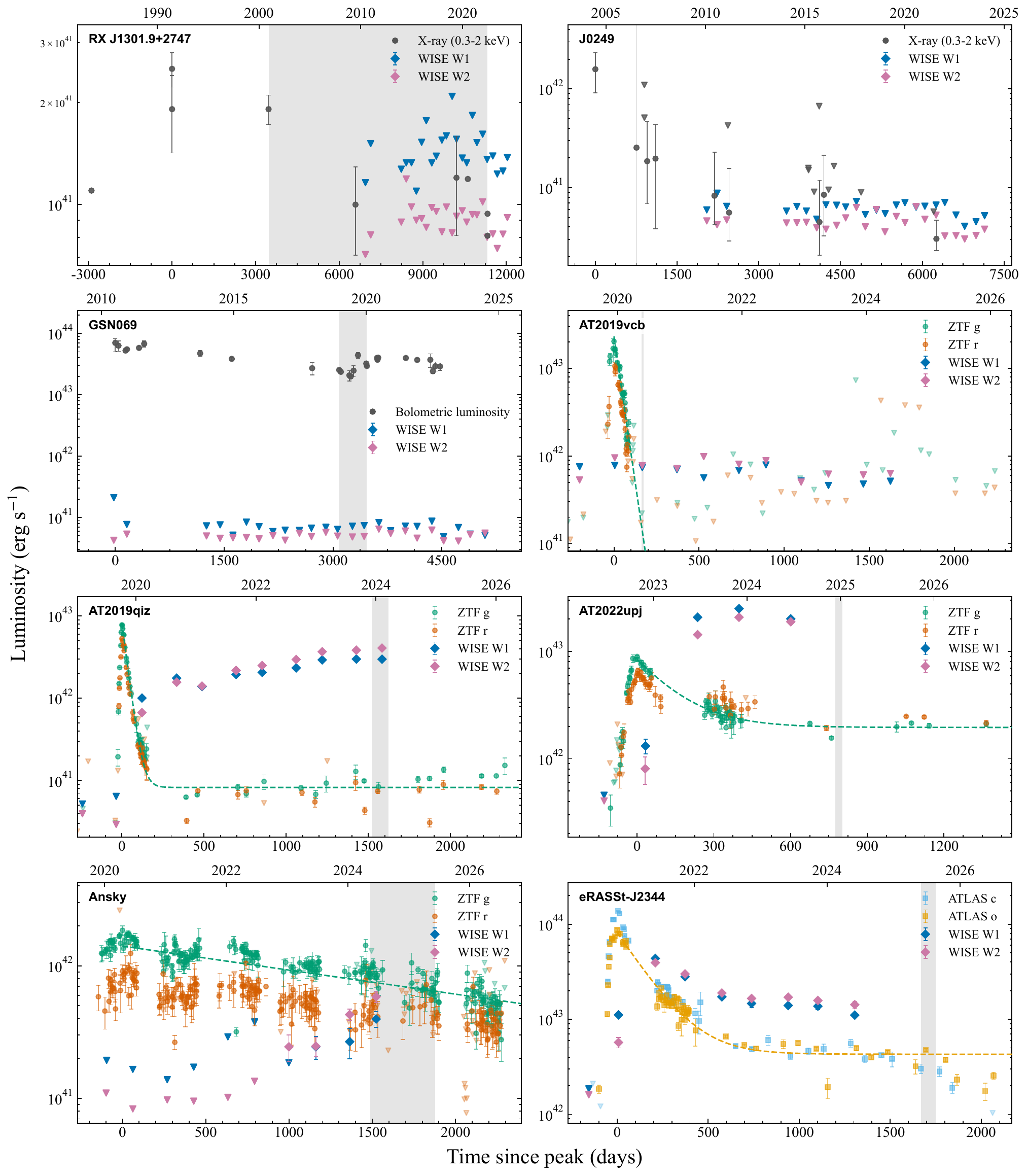}
\end{minipage}
\caption{The evolution of luminosities in multi-bands. The X-ray, optical, and infrared luminosities are shown in different colors. 
Optical and WISE luminosities are plotted as $\nu L_\nu$, where $L_\nu$ is the specific luminosity at the effective frequency $\nu$ of each band.
The inverted triangles indicate \(3\sigma\) upper limits. The gray shaded regions indicate the time intervals during which QPEs were observed. The dashed curves show the best-fitting post-peak optical luminosity evolution, obtained by fitting the reference band with an exponential decay model, with an additional constant plateau component where applicable.
}
\label{LC}
\end{figure*}

The IR echoes of AT2019qiz, AT2022upj, and eRASSt-J2344 reach dust luminosities of order $10^{43}\,\mathrm{erg\,s^{-1}}$. Ansky's echo is roughly an order of magnitude fainter, reaching $1.52\times10^{42}\,\mathrm{erg\,s^{-1}}$ at the latest epoch. Following \citet{Jiang2021}, we define the effective dust covering factor as
\begin{equation}
f_{\rm dust} \equiv \frac{L_{\rm peak,dust}}{L_{\rm peak,ouv}},
\end{equation}
where $L_{\rm peak,dust}$ denotes the maximum fitted
bolometric dust luminosity among the sampled WISE/NEOWISE epochs, rather than a fully resolved peak, and \(L_{\rm peak,ouv}\) denotes the peak bolometric luminosity of the optical/UV blackbody. To estimate \(L_{\rm peak,ouv}\), we adopted the blackbody temperature taken from the literature \citep{Yao2023, Newsome2024,Zhu2025,Homan2023} and then combined it with the peak photometry to derive the corresponding bolometric luminosity. To estimate the uncertainty of $L_{\rm dust,peak}$ caused by the sparse sampling, we assume that the peak occurs in the observing interval before or after the observed maximum epoch. For W1 and W2 separately, we limit the absolute rate of change in monochromatic luminosity \(\nu L_\nu\) to the larger of the two absolute slopes measured across these intervals. We propagate these bounds to \(L_{\rm dust,peak}\), $T_{\rm dust}$ and $f_{\rm dust}$. Under these assumptions, the peak dust luminosity can exceed the observed maximum by up to 0.05 dex for AT2022upj and 0.15 dex for eRASSt-J2344. The upper uncertainties in Table 2 include the corresponding sampling contributions for monochromatic luminosities, \(L_{\rm dust,peak}\) and $f_{\rm dust}$.
This peak luminosity ratio provides an observational measure of IR echo strength. Its relation to the geometric dust covering factor depends on light-travel-time broadening of the IR echo and on the dust optical depth to the incident radiation.

Note that the IR emission of AT2019qiz and Ansky was still rising at the end of the NEOWISE survey, so their true IR peaks are not captured by the available sampling. We therefore treat their measured maxima as lower limits on $L_{\rm peak,dust}$ and hence on $f_{\rm dust}$, obtaining $f_{\rm dust} \gtrsim 0.38$ for AT2019qiz and $f_{\rm dust} \gtrsim 0.08$ for Ansky. For AT2022upj and eRASSt-J2344, whose echoes have already turned over, the observed peaks give $f_{\rm dust} \approx 0.64$ and $\approx 0.27$, respectively. Since the echo of Ansky is still brightening, its intrinsic covering factor may well exceed 0.1. The derived quantities for all four sources are summarized in Table~\ref{tab:QPE-IR}.

Finally, we note the luminosities entering $f_{\rm dust}$ are subject to uncertainties arising from limited wavelength coverage. Spectroscopy of TDE dust echoes with the Mid-Infrared Instrument (MIRI) aboard the James Webb Space Telescope (JWST) has revealed substantial emission from cooler dust at wavelengths longer than $\sim5\,\mu$m \citep{Masterson2025}. Single-temperature fits to the W1 and W2 photometry can miss this component and thus underestimate the dust luminosity. The fitted OUV blackbody can also underestimate the total bolometric luminosity of the flare if a substantial fraction of its energy emerges in the unobserved extreme ultraviolet \citep{Guolo2024,Wu2025,Zhu2026,Hammerstein2026}. In addition, estimating $f_{\rm dust}$ requires a well-constrained OUV peak luminosity. IR-selected TDEs with weak or undetected optical counterparts, potentially owing to dust obscuration, can have large or poorly constrained peak IR-to-OUV luminosity ratios \citep{Jiang2021b,Panagiotou2023,Masterson2025,Liu2026}. Our comparison in Section~4 therefore applies to TDEs with detected OUV flares, using the same definition of $f_{\rm dust}$ as \citet{Jiang2021}.

\subsection{IR--OUV Time Delays}\label{sec:delay}

To place the IR echoes in the context of the primary TDE flares, we compile the long-term optical/UV and X-ray light curves of the eight TDE-associated QPEs, together with their WISE photometry, in Figure~\ref{LC}. The optical light curves are obtained from the forced-photometry services of the Zwicky Transient Facility (ZTF; \citealt{Masci2023}) and the Asteroid Terrestrial-impact Last Alert System (ATLAS; \citealt{atlas}), and the X-ray light curves are taken from the literature~\citep{Giustini2024,Chakraborty2021,Miniutti2023}. The optical light curves are binned in 3-day intervals during the flare phase and in 100-day intervals during the quiescent and plateau phases. All optical photometry has been corrected for Galactic extinction with $R_V = 3.1$ \citep{Cardelli1989, Schlafly2011}.
The years of the TDE peaks derived from these light curves are listed in Table~\ref{sample}, and the corresponding peak Modified Julian Dates (MJDs) of the four sources with IR echoes are given in Table~\ref{tab:QPE-IR}. For J0249 and GSN~069, Table~\ref{sample} gives only broad ranges, because their light curves do not sample the rising phase and only ROSAT upper limits are available~\citep{Shu2018,Chakraborty2021}. For the four IR-echo sources, we define the time delay between the IR and OUV peaks as $\Delta t_{\rm peak} = {\rm MJD}_{\rm peak,IR} - {\rm MJD}_{\rm peak,ouv}$, which is also listed in Table~\ref{tab:QPE-IR}.

The delays span a wide range. The echoes of eRASSt-J2344 and AT2022upj peaked $\sim$206 and $\sim$400 days after the optical peaks, respectively, whereas those of AT2019qiz and Ansky were still rising more than $\sim$1500 days after the optical peaks, when NEOWISE ended. Taking $\Delta t_{\rm peak}$ as the light-travel time from the nucleus to the dust, these delays correspond to characteristic dust radius of $R \approx c\,\Delta t_{\rm peak} \approx 0.17$ and 0.34\,pc for eRASSt-J2344 and AT2022upj, and $R \gtrsim 1.3$\,pc for both AT2019qiz and Ansky. For comparison, the dust sublimation radius expected from the peak optical/UV luminosity, $R_{\rm sub} \approx 1.3\,(L_{\rm peak,ouv}/10^{46}\,{\rm erg\,s^{-1}})^{0.5}$\,pc~\citep{Barvainis1987}, is only $\sim$0.1\,pc for AT2019qiz and Ansky. 
The OUV-based sublimation radius provide reference estimates and could be larger by a factor of $\sim3$ if unobserved EUV emission increases the luminosity available to heat the dust by an order of magnitude (see Section~\ref{dustprop}).
The characteristic radius inferred for AT2019qiz is consistent with the inner radius of the torus modeled by \citet{Wu2025} using the last five NEOWISE epochs. This radius characterizes the dust responsible for the prolonged IR rise. The early, hotter emission (Figure~\ref{QPEecho}) could arise from residual dust at smaller radius, outside the sublimation radius and close to the line of sight, as discussed by \citet{Wu2025}.
The six-month WISE cadence yields uncertainties of approximately 180 days for the delays of eRASSt-J2344 and AT2022upj, while the delays of AT2019qiz and Ansky remain lower limits because their IR peaks were not observed.

Figure~\ref{LC} also shows when the QPEs appeared relative to the TDEs. Except for AT2019vcb, whose QPE was captured only several months after the optical peak, all QPEs were detected during the late declining or plateau phase. In particular, the four most recently discovered QPEs, in AT2019qiz, AT2022upj, Ansky, and eRASSt-J2344, emerged roughly two to five years after the TDE peaks, by which time the optical emission had largely settled onto a late-time plateau.

\section{Discussion}
\label{sec:discussion}

\begin{deluxetable*}{lcccccccc}
\tablenum{2}
\tablecaption{IR and OUV Peak Properties and Dust Covering Factor of TDEs with IR echoes\label{tab:QPE-IR}}
\tablewidth{1pt}
\tablehead{
\colhead{Source}  & \colhead{${\rm MJD}_{\rm peak,IR}$}  & \colhead{log $L_{\rm peak,W1}$} & \colhead{log $L_{\rm peak,W2}$} & \colhead{log $L_{\rm peak,dust}$} & \colhead{${\rm MJD}_{\rm peak,ouv}$} & \colhead{log $L_{\rm peak,ouv}$} & \colhead{$\Delta t_{\rm peak}$} & \colhead{$f_{\rm dust}$}  }
\decimalcolnumbers
\startdata
AT2019qiz\(^{*}\) & \(60347\) & \(42.48^{+0.02}_{-0.02}\) & \(42.61^{+0.02}_{-0.02}\) & \(42.97^{+0.04}_{-0.04}\) & \(58764\) & \(43.39\) & \(\gtrsim 1600\) & \(\gtrsim 0.38\) \\
AT2022upj & \(60280\pm180\) & \(43.40^{+0.02}_{-0.03}\) & \(43.32^{+0.08}_{-0.02}\) & \(43.60^{+0.08}_{-0.02}\) & \(59879\) & \(43.80\) & \(400\pm180\) & \(0.64^{+0.13}_{-0.03}\) \\
Ansky\(^{*}\) & \(60480\) & \(41.60^{+0.07}_{-0.08}\) & \(41.77^{+0.07}_{-0.06}\) & \(42.15^{+0.16}_{-0.11}\) & \(58956\) & \(43.25\) & \(\gtrsim 1500\) & \(\gtrsim 0.08\) \\
eRASSt-J2344 & \(59370\pm180\) & \(43.64^{+0.07}_{-0.02}\) & \(43.60^{+0.11}_{-0.03}\) & \(43.86^{+0.17}_{-0.02}\) & \(59161\) & \(44.44\) & \(210\pm180\) & \(0.26^{+0.13}_{-0.02}\) \\
\enddata
\tablecomments{Column (1): source name. Column (2): MJD of the epoch with the detected highest fitted dust luminosity. The adopted $\pm180$ d uncertainty reflects the approximately
six-month WISE/NEOWISE observing cadence. Columns (3) and (4): W1 and W2 $\nu L_\nu$ at that epoch. Column (5): bolometric dust luminosity at that epoch. Columns (6) and (7): MJD and bolometric luminosity of the optical/UV peak. Column (8): observer-frame delay, $\Delta t_{\rm peak}={\rm MJD}_{\rm peak,IR}-{\rm MJD}_{\rm peak,ouv}$.   Column (9): effective dust covering factor, $f_{\rm dust}=L_{\rm peak,dust}/L_{\rm peak,ouv}$.  $^{*}$The IR emission was still rising at the last NEOWISE epoch, so the IR peak luminosities, $\Delta t_{\rm peak}$, and $f_{\rm dust}$ are lower limits.}
\end{deluxetable*}


\subsection{Ubiquitous Detection of Luminous IR echoes in TDE--QPE Associations}
\label{UbiquitousIR}

Among the eight  QPEs with a TDE association, four (AT2019qiz, AT2022upj, Ansky, and eRASSt-J2344) exhibit luminous IR echoes. The dust covering factor, defined as the ratio of IR luminosity to optical--UV luminosity, is about an order of magnitude higher than that of normal optical TDEs ($\lesssim0.01$; \citealt{Jiang2021}). The high incidence of luminous IR echoes ($>4/8$) therefore suggests that TDE--QPE associations may constitute a distinct sub-population within the broader TDE population. Strikingly, these four sources are precisely the most recently discovered QPEs in the current sample (see Table~\ref{sample}). This apparent trend may arise from the dependence of IR echo detection on the temporal coverage of the WISE survey. Indeed, only five of the eight TDE-associated QPEs have TDE occurrence times after 2010, when WISE observations became available. The sole exception is AT2019vcb, which shows no evidence for an IR echo; notably, EELRs are also absent in this source. 

For RXJ1301, J0249, and GSN~069, the candidate TDE flares may have preceded the start of WISE observations. A long-lived IR echo could nevertheless remain detectable during its decline, as observed in extreme coronal line emitters~\citep{Dou2016,Clark2024}. We examined the W1 and W2 difference-flux light curves (Appendix Figure~\ref{QPEnoecho}) for faint IR variability. Nevertheless, we find no evidence for a fading echo in these three sources and no significant IR echoes in any of the nine sources shown during the WISE observing window. In total, the observed detection fraction for luminous IR echoes is $4/8$ among QPE systems associated with TDEs or TDE candidates and $4/5$ among those whose associated flares occurred during the WISE era.

The five eROSITA sources eRO-QPE1 through eRO-QPE5 could also be associated with TDEs, although the epochs of any associated flares are unknown. None shows a significant IR echo (Appendix Figure~\ref{QPEnoecho}). If all five systems had associated TDEs during the WISE era, including them would lower the observed echo fraction from $4/5$ to $4/10$. However, QPE activity can persist for more than two decades, as observed in RXJ1301~\citep{Giustini2024}, so some or all of the putative flares could have preceded WISE. We therefore retain $4/5$ for systems with identified flares during the WISE era and report $4/10$ as the conservative lower end obtained by including all five additional systems.

\begin{figure*}
\centering
\begin{minipage}{0.9\textwidth}
\includegraphics[width=1.0\textwidth]{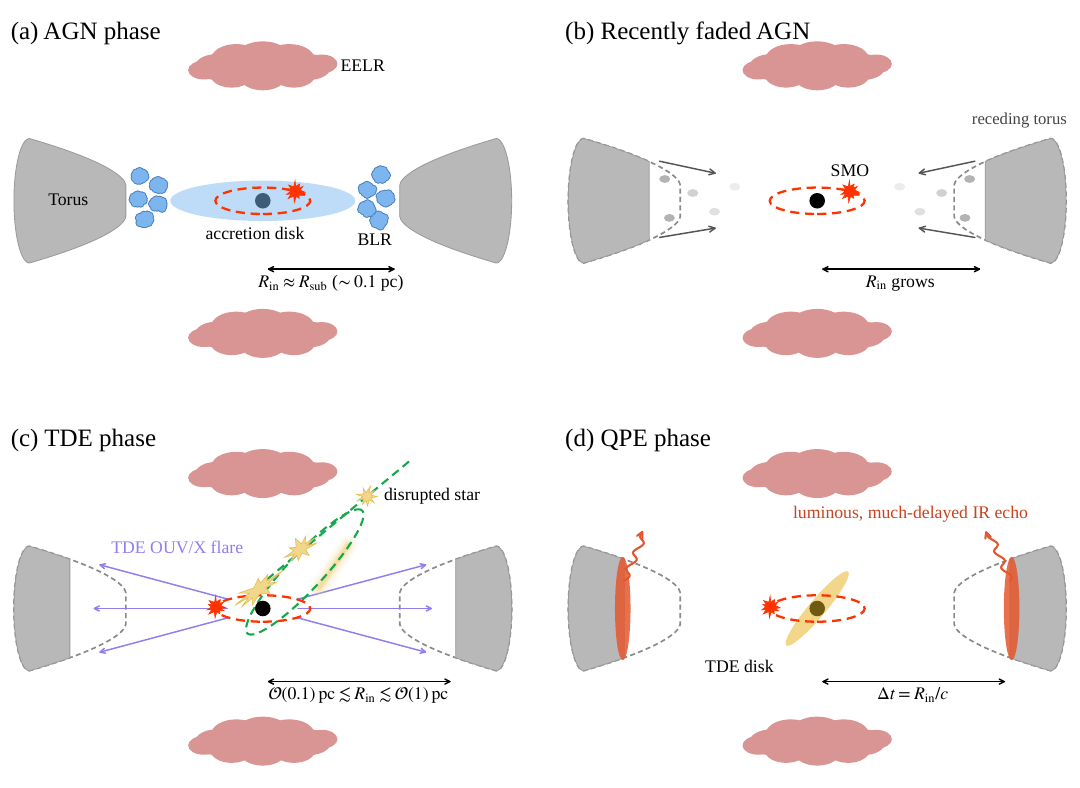}
\end{minipage}
\caption{An updated schematic illustration (not to scale) of the unified scenario of recently faded AGN--TDE--QPE, revised from Figure~1 of \citet{Embers2025} with an emphasis on the evolution of the dusty torus. (a) AGN phase: the inner edge of the torus lies at the sublimation radius ($\sim$0.1\,pc), and a stellar-mass object (SMO) orbits within the accretion disk. (b) Recently faded AGN: without replenishment, the inner dust clouds migrate inward and are depleted on a timescale of $t_{\rm infall}\sim10^4$\,yr, so that the torus recedes (dashed outline: original torus). (c) TDE phase: the OUV and X-ray flare from a TDE illuminates the remnant torus at $R_{\rm in}\gtrsim1$\,pc. (d) QPE phase: the SMO collides with the TDE disk to produce QPEs, while the heated inner face of the torus emits a luminous IR echo delayed by $\Delta t = R_{\rm in}/c$, which can exceed four years (e.g., AT2019qiz and Ansky).}
\label{cartoon}
\end{figure*}

\subsection{IR Echoes as Tracers of a Remnant Torus: Independent Evidence for Recently Faded AGNs}

While EELRs provide strong evidence of recent nuclear activity, they do not uniquely confirm a prior AGN phase. An elevated TDE rate could, in principle, produce similar emission through long-lived ionizing radiation from TDE accretion disks on hundred-light-year scales~\citep{Wevers2024-TDE,Mummery2025}, although neither sustained high TDE rates nor such long-lived disk emission has yet been directly observed.

We propose that the ubiquitous IR echoes provide an independent constraint on the origin of TDE--QPE associations. First, the dust covering factors inferred from the four detected echoes are about an order of magnitude higher than those of typical optical TDEs in quiescent galaxies and instead comparable to those of AGN torus (Section~\ref{UbiquitousIR}). Second, the echoes of AT2019qiz and Ansky were still rising more than four years after the optical peaks (Section~\ref{sec:delay}), whereas those of normal TDEs typically peak within about a year and trace dust near the sublimation radius~\citep{Jiang2016,vV2016,Jiang2021}. Such long delays place the dust more than an order of magnitude beyond the sublimation radius, in agreement with the inner radius of $R \gtrsim 1.2$\,pc around a $\sim10^6\,M_\odot$ black hole inferred from detailed echo modeling of AT2019qiz~\citep{Wu2025}. Since the inner edge of an active AGN torus is set by sublimation, such a large inner radius for the main torus is unexpected, but it arises naturally if the torus recedes after the AGN fades. In clumpy torus models~\citep{Krolik1988}, inelastic cloud collisions dissipate orbital energy and drive the clouds inward. Once AGN activity ceases and dust replenishment halts, the inner dust is depleted by inward migration on a timescale of $t_{\rm infall} \sim 10^4$\,yr, while the outer dust remains intact, thereby enlarging the inner radius. Note that the shorter delays of eRASSt-J2344 and AT2022upj are roughly compatible with dust near the sublimation radius of the flare if unobserved extreme-UV emission substantially increases the luminosity available for dust heating. Within the recently faded AGN scenario, these smaller radius could also reflect less depletion of the inner torus following a more recent decline in AGN activity.

Recent observations of Ansky with VLT/MUSE and JWST/MIRI add a complication to its interpretation. They point to low-level nuclear accretion before the 2019 flare, consistent with either a low-luminosity AGN or a long-lived accretion disk from an earlier TDE \citep{SanchezSaez2026}. The dust radius inferred from the IR echo far exceeds the sublimation radius expected for both the weak pre-flare activity and the 2019 flare. If the pre-flare activity was powered by an AGN, it could represent residual accretion after a decline from a much brighter phase, and the large dust radius could be a natural consequence of a receding torus. Ansky therefore remains compatible with the recently faded AGN scenario.

The IR echoes probe the pc-scale dust distribution and thus complement the record of past nuclear activity preserved in kpc-scale EELRs (Figure~\ref{cartoon}).
Individual TDEs can sublimate dust only out to $\sim$0.1\,pc (Section~\ref{sec:delay}), an order of magnitude short of the cavities implied in AT2019qiz and Ansky, and it is unclear how an elevated TDE rate could build or sustain a geometrically thick dust structure with a large covering factor. Even if EELRs could be produced by repeated TDEs, the combination of an EELR and a luminous, much-delayed IR echo therefore strongly favors a recently faded AGN whose torus has been receding since the nuclear activity ceased.

The non-detection of IR echoes in the earlier TDE--QPE systems does not rule out such a torus, as their TDEs likely occurred well before the WISE era (Section~\ref{UbiquitousIR}). In the absence of IR echo constraints, a recent optical polarimetric study of GSN~069 provides indirect support for a torus~\citep{AgisGonzalez2026}. The polarization degree is consistent with zero at the nucleus and rises to $\sim$1.5\% at $\sim$2\,kpc, indicating a polarization echo from a recently faded nucleus. Although this echo alone cannot distinguish a faded AGN from an elevated TDE rate, the polarization angle is aligned with the elongated emission-line morphology of the EELR, suggestive of relic ionization cones. If this alignment reflects collimated illumination rather than an intrinsically one-sided gas distribution, it would point to an obscuring torus, a structure that, as argued above, repeated TDEs are not expected to build or maintain. Moreover, since the scattered light traces the nucleus as it was only several thousand years ago, a timescale shorter than $t_{\rm infall}$, such a torus may well survive today. While this geometric evidence remains tentative~\citep{AgisGonzalez2026}, it is consistent with the IR echo results from the more recent TDE--QPE systems. Spatially resolved polarimetry, together with observations of neutral gas outside the putative cones, would provide a more stringent test of this scenario.

\section{Conclusion}
\label{sec:conclusion}

In this work, we have updated the observational census of QPEs and examined their connections with TDEs, EELRs, and IR echoes. Our main results are summarized as follows.

\begin{enumerate}
\item Of the 13 currently known QPEs, eight are associated with TDEs or TDE candidates. The four most recently discovered QPEs all emerged two to five years after their TDE peaks, during the late declining or plateau phases.

\item Using time-resolved WISE/NEOWISE photometry, we identify luminous IR echoes in four TDE--QPE systems, namely AT2019qiz, AT2022upj, Ansky, and eRASSt-J2344. Their dust covering factors ($f_{\rm dust} > 0.08$ -- $0.64$) are an order of magnitude higher than those of normal optical TDEs ($f_{\rm dust} \lesssim 0.01$).

\item IR echoes are detected in four of the five TDE--QPE systems whose TDEs occurred during the WISE era, with AT2019vcb as the sole exception. After accounting for the limited WISE temporal coverage, the intrinsic incidence of luminous IR echoes in TDE--QPE associations could be as high as 4/5, suggesting that these systems constitute a distinct sub-population of TDEs.

\item The IR--OUV delays range from $\sim$200 days in eRASSt-J2344 to more than four years in AT2019qiz and Ansky, whose echoes were still rising when NEOWISE ended. The much-delayed dust in the latter two lies at $R \gtrsim 1.3$\,pc, more than an order of magnitude beyond the dust sublimation radius set by the TDE luminosity.

\item The high covering factors and parsec-scale dust-free cavities point to remnant dusty tori that have been receding since the AGN faded. Because an elevated TDE rate is unlikely to build or sustain such structures, the combination of luminous, much-delayed IR echoes and kiloparsec-scale EELRs favors recently faded AGNs over repeated TDEs as the origin of these relics.
\end{enumerate}

Taken together, our results provide strong support for the scenario proposed in \citetalias{Embers2025}. Once an AGN fades, its legacy does not vanish at once. The kiloparsec-scale EELRs, the parsec-scale dusty torus, and the population of quasi-circular EMRIs built up during the active phase all persist as embers of the extinct AGN, and a subsequent TDE rekindles them (Figure~\ref{cartoon}): its flare illuminates the remnant torus, and its accretion disk becomes the target with which an EMRI collides twice per orbit, each passage powering an X-ray eruption. Because the remnant torus and the EMRI population are relics of the same recent AGN phase, the scenario makes a clear and testable prediction: TDEs with luminous IR echoes should be the most promising QPE hosts. This prediction also suggests an efficient strategy for discovering new QPEs. We therefore advocate a three-step search: optical TDEs are first discovered by wide-field time-domain surveys such as the Vera C. Rubin Observatory Legacy Survey of Space and Time (LSST; \citealt{Ivezi2019}) and the Wide Field Survey Telescope (WFST; \citealt{Wang2023WFST}), then screened for luminous IR echoes, and finally monitored with sensitive X-ray facilities, including Einstein Probe~\citep{Yuan2025EP} and XMM-Newton at present and, in the near future, the Chasing All Transients Constellation Hunters (CATCH) space mission~\citep{Li2023CATCH} and the enhanced X-ray Timing and Polarimetry mission (eXTP; \citealt{Yi2025eXTP}). Although NEOWISE has ended, IR echoes can still be identified with SPHEREx~\citep{Bock2026SPHEREx}, the upcoming NEO Surveyor~\citep{Mainzer2023NEOS}, and ground-based near-IR follow-up. Since the QPEs in our sample emerged months to several years after the TDE peaks (Figure~\ref{LC}), sustained X-ray monitoring over multiple years will be essential. Such a targeted search is expected to substantially enlarge the QPE sample, to directly test the recently faded AGN scenario, and to probe the EMRI population around SMBHs.


\begin{acknowledgments}
We thank the anonymous referee for the constructive comments, which have significantly improved the manuscript.
This work is supported by the National Natural Science Foundation of China (grants 12522303,12393814,12673052), the Strategic Priority Research Program of the Chinese Academy of Sciences (XDB0550200).
This research makes use of data products from the Wide-field Infrared Survey Explorer, which is a joint project of the University of California, Los Angeles, and the Jet Propulsion Laboratory/California Institute of Technology, funded by the National Aeronautics and Space Administration. This research also makes use of data products from NEOWISE-R, which is a project of the Jet Propulsion Laboratory/California Institute of Technology, funded by the Planetary Science Division of the National Aeronautics and Space Administration. This research has made use of the NASA/IPAC Infrared Science Archive, which is operated by the California Institute of Technology, under contract with the National Aeronautics and Space Administration.
\end{acknowledgments}




\appendix

\section{WISE Light Curves of QPE Sources without Significant Infrared Echo Detections}

\begin{figure*}
\centering
\figurenum{A1}
\begin{minipage}{1.0\textwidth}
\includegraphics[width=\textwidth]{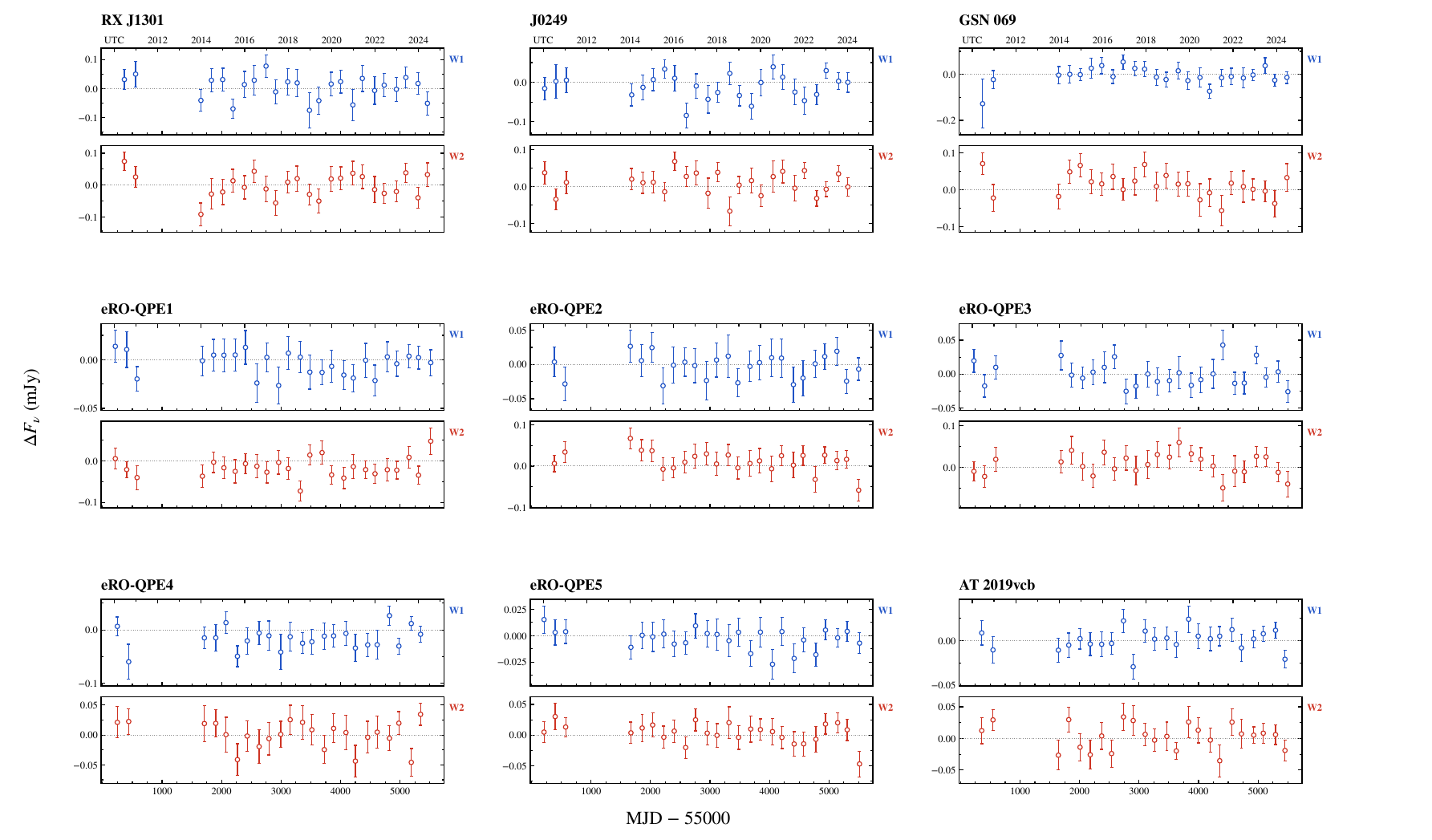}
\end{minipage}
\caption{WISE difference-flux light curves in W1 (3.4\,$\mu$m, blue circles) and W2 (4.6\,$\mu$m, red squares) for the nine QPE sources without significant IR echo detections. For each source and band, the mean of the first four epochs was used as the reference. The symbol conventions follow those in Figure~\ref{QPEecho}.}
\label{QPEnoecho}
\end{figure*}

\clearpage
\bibliography{main}{}

\begin{thebibliography}{}
\expandafter\ifx\csname natexlab\endcsname\relax\def\natexlab#1{#1}\fi
\providecommand{\url}[1]{\href{#1}{#1}}
\providecommand{\dodoi}[1]{doi:~\href{http://doi.org/#1}{\nolinkurl{#1}}}
\providecommand{\doeprint}[1]{\href{http://ascl.net/#1}{\nolinkurl{http://ascl.net/#1}}}
\providecommand{\doarXiv}[1]{\href{https://arxiv.org/abs/#1}{\nolinkurl{https://arxiv.org/abs/#1}}}

\bibitem[{{Ag{\'\i}s-Gonz{\'a}lez} {et~al.}(2026){Ag{\'\i}s-Gonz{\'a}lez}, {Hutsem{\'e}kers}, {Liodakis}, {Cazzoli}, {Sluse}, {Miniutti}, {M{\'a}rquez}, {Masegosa}, {Marin}, {Acosta-Pulido}, \& {Ramos Almeida}}]{AgisGonzalez2026}
{Ag{\'\i}s-Gonz{\'a}lez}, B., {Hutsem{\'e}kers}, D., {Liodakis}, I., {et~al.} 2026, \aap, 705, L13, \dodoi{10.1051/0004-6361/202557342}

\bibitem[{{Arcodia} {et~al.}(2021){Arcodia}, {Merloni}, {Nandra}, {Buchner}, {Salvato}, {Pasham}, {Remillard}, {Comparat}, {Lamer}, {Ponti}, {Malyali}, {Wolf}, {Arzoumanian}, {Bogensberger}, {Buckley}, {Gendreau}, {Gromadzki}, {Kara}, {Krumpe}, {Markwardt}, {Ramos-Ceja}, {Rau}, {Schramm}, \& {Schwope}}]{Arcodia2021}
{Arcodia}, R., {Merloni}, A., {Nandra}, K., {et~al.} 2021, \nat, 592, 704, \dodoi{10.1038/s41586-021-03394-6}

\bibitem[{{Arcodia} {et~al.}(2024){Arcodia}, {Liu}, {Merloni}, {Malyali}, {Rau}, {Chakraborty}, {Goodwin}, {Buckley}, {Brink}, {Gromadzki}, {Arzoumanian}, {Buchner}, {Kara}, {Nandra}, {Ponti}, {Salvato}, {Anderson}, {Baldini}, {Grotova}, {Krumpe}, {Maitra}, {Miller-Jones}, \& {Ramos-Ceja}}]{Arcodia2024}
{Arcodia}, R., {Liu}, Z., {Merloni}, A., {et~al.} 2024, \aap, 684, A64, \dodoi{10.1051/0004-6361/202348881}

\bibitem[{{Arcodia} {et~al.}(2025){Arcodia}, {Baldini}, {Merloni}, {Rau}, {Nandra}, {Chakraborty}, {Goodwin}, {Page}, {Buchner}, {Masterson}, {Monageng}, {Arzoumanian}, {Buckley}, {Kara}, {Ponti}, {Ramos-Ceja}, {Salvato}, {Gendreau}, {Grotova}, \& {Krumpe}}]{Arcodia2025}
{Arcodia}, R., {Baldini}, P., {Merloni}, A., {et~al.} 2025, \apj, 989, 13, \dodoi{10.3847/1538-4357/adec9b}

\bibitem[{{Baldini} {et~al.}(2026){Baldini}, {Rau}, {Merloni}, {Trakhtenbrot}, {Arcodia}, {Giustini}, {Miniutti}, {Brennan}, {Freyberg}, {S{\'a}nchez-S{\'a}ez}, {Grotova}, {Liu}, {Lian}, \& {Nandra}}]{Baldini2026}
{Baldini}, P., {Rau}, A., {Merloni}, A., {et~al.} 2026, \aap, 706, L15, \dodoi{10.1051/0004-6361/202558241}

\bibitem[{{Barvainis}(1987)}]{Barvainis1987}
{Barvainis}, R. 1987, \apj, 320, 537, \dodoi{10.1086/165571}

\bibitem[{{Becker}(2015)}]{Becker2015}
{Becker}, A. 2015, {HOTPANTS: High Order Transform of PSF ANd Template Subtraction}, Astrophysics Source Code Library, record ascl:1504.004.
\newblock \doeprint{1504.004}

\bibitem[{{Bock} {et~al.}(2026){Bock}, {Aboobaker}, {Adamo}, {Akeson}, {Alred}, {Alibay}, {Ashby}, {Bach}, {Bleem}, {Bolton}, \& et~al.}]{Bock2026SPHEREx}
{Bock}, J.~J., {Aboobaker}, A.~M., {Adamo}, J., {et~al.} 2026, \apj, 999, 139, \dodoi{10.3847/1538-4357/ae2be2}

\bibitem[{{Bykov} {et~al.}(2025){Bykov}, {Gilfanov}, {Sunyaev}, \& {Medvedev}}]{Bykov2025}
{Bykov}, S.~D., {Gilfanov}, M.~R., {Sunyaev}, R.~A., \& {Medvedev}, P.~S. 2025, \mnras, 540, 30, \dodoi{10.1093/mnras/staf686}

\bibitem[{{Cardelli} {et~al.}(1989){Cardelli}, {Clayton}, \& {Mathis}}]{Cardelli1989}
{Cardelli}, J.~A., {Clayton}, G.~C., \& {Mathis}, J.~S. 1989, \apj, 345, 245, \dodoi{10.1086/167900}

\bibitem[{{Chakraborty} {et~al.}(2021){Chakraborty}, {Kara}, {Masterson}, {Giustini}, {Miniutti}, \& {Saxton}}]{Chakraborty2021}
{Chakraborty}, J., {Kara}, E., {Masterson}, M., {et~al.} 2021, \apjl, 921, L40, \dodoi{10.3847/2041-8213/ac313b}

\bibitem[{{Chakraborty} {et~al.}(2025{\natexlab{a}}){Chakraborty}, {Drummond}, {Bonetti}, {Franchini}, {Kejriwal}, {Miniutti}, {Arcodia}, {Hughes}, {Duque}, {Kara}, \& et~al.}]{Chakraborty2025b}
{Chakraborty}, J., {Drummond}, L.~V., {Bonetti}, M., {et~al.} 2025{\natexlab{a}}, \apj, 992, 120, \dodoi{10.3847/1538-4357/ae003b}

\bibitem[{{Chakraborty} {et~al.}(2025{\natexlab{b}}){Chakraborty}, {Kara}, {Arcodia}, {Buchner}, {Giustini}, {Hern{\'a}ndez-Garc{\'\i}a}, {Linial}, {Masterson}, {Miniutti}, {Mummery}, {Panagiotou}, {Quintin}, \& {S{\'a}nchez-S{\'a}ez}}]{Chakraborty2025}
{Chakraborty}, J., {Kara}, E., {Arcodia}, R., {et~al.} 2025{\natexlab{b}}, \apjl, 983, L39, \dodoi{10.3847/2041-8213/adc2f8}

\bibitem[{{Chen} {et~al.}(2026){Chen}, {You}, {Miniutti}, {Jiang}, {Pan}, {Yang}, {Fan}, {Liao}, {Ding}, {Zhu}, \& et~al.}]{Chen2026}
{Chen}, B.-A., {You}, B., {Miniutti}, G., {et~al.} 2026, \prd, 114, 103037, \dodoi{10.1103/c326-h7cs}

\bibitem[{{Clark} {et~al.}(2024){Clark}, {Graur}, {Callow}, {Aguilar}, {Ahlen}, {Anderson}, {Berger}, {M{\"u}ller-Bravo}, {Brink}, {Brooks}, \& et~al.}]{Clark2024}
{Clark}, P., {Graur}, O., {Callow}, J., {et~al.} 2024, \mnras, 528, 7076, \dodoi{10.1093/mnras/stae460}

\bibitem[{{De} {et~al.}(2026){De}, {Simcoe}, {Meisner}, {Masterson}, {Hillenbrand}, {Panagiotou}, {Karambelkar}, {Mo}, {Eilers}, {Frostig}, \& et~al.}]{De2026}
{De}, K., {Simcoe}, R., {Meisner}, A.~M., {et~al.} 2026, arXiv e-prints, arXiv:2611.38160, \dodoi{10.48550/arXiv.2611.38160}

\bibitem[{{Dewangan} {et~al.}(2000){Dewangan}, {Singh}, {Mayya}, \& {Anupama}}]{Dewangan2000}
{Dewangan}, G.~C., {Singh}, K.~P., {Mayya}, Y.~D., \& {Anupama}, G.~C. 2000, \mnras, 318, 309, \dodoi{10.1046/j.1365-8711.2000.03755.x}

\bibitem[{{Dou} {et~al.}(2016){Dou}, {Wang}, {Jiang}, {Yang}, {Lyu}, \& {Zhou}}]{Dou2016}
{Dou}, L., {Wang}, T.-g., {Jiang}, N., {et~al.} 2016, \apj, 832, 188, \dodoi{10.3847/0004-637X/832/2/188}

\bibitem[{{Draine} \& {Lee}(1984)}]{Draine1984}
{Draine}, B.~T., \& {Lee}, H.~M. 1984, \apj, 285, 89, \dodoi{10.1086/162480}

\bibitem[{{French} {et~al.}(2016){French}, {Arcavi}, \& {Zabludoff}}]{French2016}
{French}, K.~D., {Arcavi}, I., \& {Zabludoff}, A. 2016, \apjl, 818, L21, \dodoi{10.3847/2041-8205/818/1/L21}

\bibitem[{{Giustini} {et~al.}(2024){Giustini}, {Miniutti}, {Arcodia}, {Goodwin}, {Alexander}, {Chakraborty}, {Buchner}, {Kosec}, {Saxton}, {Bonetti}, \& et~al.}]{Giustini2024}
{Giustini}, M., {Miniutti}, G., {Arcodia}, R., {et~al.} 2024, \aap, 692, A15, \dodoi{10.1051/0004-6361/202450861}

\bibitem[{{Guolo} {et~al.}(2024){Guolo}, {Pasham}, {Zaja{\v{c}}ek}, {Coughlin}, {Gezari}, {Sukov{\'a}}, {Wevers}, {Witzany}, {Tombesi}, {van Velzen}, {Alexander}, {Yao}, {Arcodia}, {Karas}, {Miller-Jones}, {Remillard}, {Gendreau}, \& {Ferrara}}]{Guolo2024}
{Guolo}, M., {Pasham}, D.~R., {Zaja{\v{c}}ek}, M., {et~al.} 2024, Nature Astronomy, 8, 347, \dodoi{10.1038/s41550-023-02178-4}

\bibitem[{{Hammerstein} {et~al.}(2026){Hammerstein}, {Chornock}, {Somalwar}, {Margutti}, {Mockler}, {Aspegren}, {Sfaradi}, {LeBaron}, {Carney}, {Filippenko}, \& et~al.}]{Hammerstein2026}
{Hammerstein}, E., {Chornock}, R., {Somalwar}, J., {et~al.} 2026, arXiv e-prints, arXiv:2609.28460, \dodoi{10.48550/arXiv.2609.28460}

\bibitem[{{Hern{\'a}ndez-Garc{\'\i}a} {et~al.}(2025){Hern{\'a}ndez-Garc{\'\i}a}, {Chakraborty}, {S{\'a}nchez-S{\'a}ez}, {Ricci}, {Cuadra}, {McKernan}, {Ford}, {Ar{\'e}valo}, {Rau}, {Arcodia}, {Kara}, {Liu}, {Merloni}, {Bruni}, {Goodwin}, {Arzoumanian}, {Assef}, {Baldini}, {Bayo}, {Bauer}, {Bernal}, {Brightman}, {Calistro Rivera}, {Gendreau}, {Homan}, {Krumpe}, {Lira}, {Mart{\'\i}nez-Aldama}, {Salvato}, \& {Sotomayor}}]{Her2025}
{Hern{\'a}ndez-Garc{\'\i}a}, L., {Chakraborty}, J., {S{\'a}nchez-S{\'a}ez}, P., {et~al.} 2025, Nature Astronomy, 9, 895, \dodoi{10.1038/s41550-025-02523-9}

\bibitem[{{Homan} {et~al.}(2023){Homan}, {Krumpe}, {Markowitz}, {Saha}, {Gokus}, {Partington}, {Lamer}, {Malyali}, {Liu}, {Rau}, {Grotova}, {Cackett}, {Buckley}, {Ciroi}, {Di Mille}, {Gendreau}, {Gromadzki}, {Krishnan}, {Schramm}, \& {Steiner}}]{Homan2023}
{Homan}, D., {Krumpe}, M., {Markowitz}, A., {et~al.} 2023, \aap, 672, A167, \dodoi{10.1051/0004-6361/202245078}

\bibitem[{{Ivezi{\'c}} {et~al.}(2019){Ivezi{\'c}}, {Kahn}, {Tyson}, {Abel}, {Acosta}, {Allsman}, {Alonso}, {AlSayyad}, {Anderson}, {Andrew}, {Angel}, {Angeli}, {Ansari}, {Antilogus}, {Araujo}, {Armstrong}, {Arndt}, {Astier}, {Aubourg}, {Auza}, {Axelrod}, {Bard}, {Barr}, {Barrau}, {Bartlett}, {Bauer}, {Bauman}, {Baumont}, {Bechtol}, {Bechtol}, {Becker}, {Becla}, {Beldica}, {Bellavia}, {Bianco}, {Biswas}, {Blanc}, {Blazek}, {Blandford}, {Bloom}, {Bogart}, {Bond}, {Booth}, {Borgland}, {Borne}, {Bosch}, {Boutigny}, {Brackett}, {Bradshaw}, {Brandt}, {Brown}, {Bullock}, {Burchat}, {Burke}, {Cagnoli}, {Calabrese}, {Callahan}, {Callen}, {Carlin}, {Carlson}, {Chandrasekharan}, {Charles-Emerson}, {Chesley}, {Cheu}, {Chiang}, {Chiang}, {Chirino}, {Chow}, {Ciardi}, {Claver}, {Cohen-Tanugi}, {Cockrum}, {Coles}, {Connolly}, {Cook}, {Cooray}, {Covey}, {Cribbs}, {Cui}, {Cutri}, {Daly}, {Daniel}, {Daruich}, {Daubard}, {Daues}, {Dawson}, {Delgado}, {Dellapenna}, {de Peyster}, {de Val-Borro}, {Digel}, {Doherty}, {Dubois},
  {Dubois-Felsmann}, {Durech}, {Economou}, {Eifler}, {Eracleous}, {Emmons}, {Fausti Neto}, {Ferguson}, {Figueroa}, {Fisher-Levine}, {Focke}, {Foss}, {Frank}, {Freemon}, {Gangler}, {Gawiser}, {Geary}, {Gee}, {Geha}, {Gessner}, {Gibson}, {Gilmore}, {Glanzman}, {Glick}, {Goldina}, {Goldstein}, {Goodenow}, {Graham}, {Gressler}, {Gris}, {Guy}, {Guyonnet}, {Haller}, {Harris}, {Hascall}, {Haupt}, {Hernandez}, {Herrmann}, {Hileman}, {Hoblitt}, {Hodgson}, {Hogan}, {Howard}, {Huang}, {Huffer}, {Ingraham}, {Innes}, {Jacoby}, {Jain}, {Jammes}, {Jee}, {Jenness}, {Jernigan}, {Jevremovi{\'c}}, {Johns}, {Johnson}, {Johnson}, {Jones}, {Juramy-Gilles}, {Juri{\'c}}, {Kalirai}, {Kallivayalil}, {Kalmbach}, {Kantor}, {Karst}, {Kasliwal}, {Kelly}, {Kessler}, {Kinnison}, {Kirkby}, {Knox}, {Kotov}, {Krabbendam}, {Krughoff}, {Kub{\'a}nek}, {Kuczewski}, {Kulkarni}, {Ku}, {Kurita}, {Lage}, {Lambert}, {Lange}, {Langton}, {Le Guillou}, {Levine}, {Liang}, {Lim}, {Lintott}, {Long}, {Lopez}, {Lotz}, {Lupton}, {Lust}, {MacArthur}, {Mahabal},
  {Mandelbaum}, {Markiewicz}, {Marsh}, {Marshall}, {Marshall}, {May}, {McKercher}, {McQueen}, {Meyers}, {Migliore}, {Miller}, \& {Mills}}]{Ivezi2019}
{Ivezi{\'c}}, {\v{Z}}., {Kahn}, S.~M., {Tyson}, J.~A., {et~al.} 2019, \apj, 873, 111, \dodoi{10.3847/1538-4357/ab042c}

\bibitem[{{Jiang} {et~al.}(2016){Jiang}, {Dou}, {Wang}, {Yang}, {Lyu}, \& {Zhou}}]{Jiang2016}
{Jiang}, N., {Dou}, L., {Wang}, T., {et~al.} 2016, \apjl, 828, L14, \dodoi{10.3847/2041-8205/828/1/L14}

\bibitem[{{Jiang} \& {Pan}(2025)}]{Embers2025}
{Jiang}, N., \& {Pan}, Z. 2025, \apjl, 983, L18, \dodoi{10.3847/2041-8213/adc456}

\bibitem[{{Jiang} {et~al.}(2021{\natexlab{a}}){Jiang}, {Wang}, {Hu}, {Sun}, {Dou}, \& {Xiao}}]{Jiang2021}
{Jiang}, N., {Wang}, T., {Hu}, X., {et~al.} 2021{\natexlab{a}}, \apj, 911, 31, \dodoi{10.3847/1538-4357/abe772}

\bibitem[{{Jiang} {et~al.}(2021{\natexlab{b}}){Jiang}, {Wang}, {Dou}, {Shu}, {Hu}, {Liu}, {Wang}, {Yan}, {Sheng}, {Yang}, \& et~al.}]{Jiang2021b}
{Jiang}, N., {Wang}, T., {Dou}, L., {et~al.} 2021{\natexlab{b}}, \apjs, 252, 32, \dodoi{10.3847/1538-4365/abd1dc}

\bibitem[{{Krolik} \& {Begelman}(1988)}]{Krolik1988}
{Krolik}, J.~H., \& {Begelman}, M.~C. 1988, \apj, 329, 702, \dodoi{10.1086/166414}

\bibitem[{{Li} {et~al.}(2023){Li}, {Yin}, {Li}, {Tao}, {Wen}, {Zhang}, {Qi}, {Zhang}, {Zhao}, {Li}, \& et~al.}]{Li2023CATCH}
{Li}, P., {Yin}, Q.-Q., {Li}, Z., {et~al.} 2023, Experimental Astronomy, 55, 447, \dodoi{10.1007/s10686-022-09879-0}

\bibitem[{{Linial} \& {Metzger}(2023)}]{Linial2023}
{Linial}, I., \& {Metzger}, B.~D. 2023, \apj, 957, 34, \dodoi{10.3847/1538-4357/acf65b}

\bibitem[{{Liu} {et~al.}(2026){Liu}, {Sun}, {Jiang}, {Shu}, {Wang}, {Wang}, {Cutri}, {Dou}, {Zhang}, {Zhu}, \& et~al.}]{Liu2026}
{Liu}, H., {Sun}, L., {Jiang}, N., {et~al.} 2026, \apj, 1005, 178, \dodoi{10.3847/1538-4357/ae7362}

\bibitem[{{Lu} {et~al.}(2016){Lu}, {Kumar}, \& {Evans}}]{Lu2016}
{Lu}, W., {Kumar}, P., \& {Evans}, N.~J. 2016, \mnras, 458, 575, \dodoi{10.1093/mnras/stw307}

\bibitem[{{Mainzer} {et~al.}(2014){Mainzer}, {Bauer}, {Cutri}, {Grav}, {Masiero}, {Beck}, {Clarkson}, {Conrow}, {Dailey}, {Eisenhardt}, {Fabinsky}, {Fajardo-Acosta}, {Fowler}, {Gelino}, {Grillmair}, {Heinrichsen}, {Kendall}, {Kirkpatrick}, {Liu}, {Masci}, {McCallon}, {Nugent}, {Papin}, {Rice}, {Royer}, {Ryan}, {Sevilla}, {Sonnett}, {Stevenson}, {Thompson}, {Wheelock}, {Wiemer}, {Wittman}, {Wright}, \& {Yan}}]{Mainzer2014}
{Mainzer}, A., {Bauer}, J., {Cutri}, R.~M., {et~al.} 2014, \apj, 792, 30, \dodoi{10.1088/0004-637X/792/1/30}

\bibitem[{{Mainzer} {et~al.}(2023){Mainzer}, {Masiero}, {Abell}, {Bauer}, {Bottke}, {Buratti}, {Carey}, {Cotto-Figueroa}, {Cutri}, {Dahlen}, \& et~al.}]{Mainzer2023NEOS}
{Mainzer}, A.~K., {Masiero}, J.~R., {Abell}, P.~A., {et~al.} 2023, \psj, 4, 224, \dodoi{10.3847/PSJ/ad0468}

\bibitem[{{Masci} {et~al.}(2023){Masci}, {Laher}, {Rusholme}, {Shupe}, {Paladini}, {Groom}, {Wold}, {Miller}, \& {Drake}}]{Masci2023}
{Masci}, F.~J., {Laher}, R.~R., {Rusholme}, B., {et~al.} 2023, arXiv e-prints, arXiv:2305.16279, \dodoi{10.48550/arXiv.2305.16279}

\bibitem[{{Masterson} {et~al.}(2024){Masterson}, {De}, {Panagiotou}, {Kara}, {Arcavi}, {Eilers}, {Frostig}, {Gezari}, {Grotova}, {Liu}, \& et~al.}]{Masterson2024}
{Masterson}, M., {De}, K., {Panagiotou}, C., {et~al.} 2024, \apj, 961, 211, \dodoi{10.3847/1538-4357/ad18bb}

\bibitem[{{Masterson} {et~al.}(2025){Masterson}, {De}, {Panagiotou}, {Kara}, {Lu}, {Eilers}, {Guolo}, {Rest}, {Ricci}, \& {van Velzen}}]{Masterson2025}
---. 2025, \apjl, 988, L48, \dodoi{10.3847/2041-8213/ade153}

\bibitem[{{Mathis} {et~al.}(1977){Mathis}, {Rumpl}, \& {Nordsieck}}]{Mathis1977}
{Mathis}, J.~S., {Rumpl}, W., \& {Nordsieck}, K.~H. 1977, \apj, 217, 425, \dodoi{10.1086/155591}

\bibitem[{{Meisner} \& {Schlafly}(2019)}]{Meisner2019}
{Meisner}, A., \& {Schlafly}, E. 2019, {unwise\_psf: PSF models for unWISE coadds}, Astrophysics Source Code Library, record ascl:1901.004.
\newblock \doeprint{1901.004}

\bibitem[{{Meisner} {et~al.}(2018){Meisner}, {Lang}, \& {Schlegel}}]{Meisner2018}
{Meisner}, A.~M., {Lang}, D., \& {Schlegel}, D.~J. 2018, \aj, 156, 69, \dodoi{10.3847/1538-3881/aacbcd}

\bibitem[{{Miniutti} {et~al.}(2023){Miniutti}, {Giustini}, {Arcodia}, {Saxton}, {Chakraborty}, {Read}, \& {Kara}}]{Miniutti2023}
{Miniutti}, G., {Giustini}, M., {Arcodia}, R., {et~al.} 2023, \aap, 674, L1, \dodoi{10.1051/0004-6361/202346653}

\bibitem[{{Miniutti} {et~al.}(2019){Miniutti}, {Saxton}, {Giustini}, {Alexander}, {Fender}, {Heywood}, {Monageng}, {Coriat}, {Tzioumis}, {Read}, {Knigge}, {Gandhi}, {Pretorius}, \& {Ag{\'\i}s-Gonz{\'a}lez}}]{Miniutti2019GSN069}
{Miniutti}, G., {Saxton}, R.~D., {Giustini}, M., {et~al.} 2019, \nat, 573, 381, \dodoi{10.1038/s41586-019-1556-x}

\bibitem[{{Mummery} {et~al.}(2025){Mummery}, {Guolo}, {Matthews}, {Newsome}, {Lintott}, \& {Keel}}]{Mummery2025}
{Mummery}, A., {Guolo}, M., {Matthews}, J., {et~al.} 2025, \mnras, 544, 2262, \dodoi{10.1093/mnras/staf1649}

\bibitem[{{Newsome} {et~al.}(2024){Newsome}, {Arcavi}, {Howell}, {McCully}, {Terreran}, {Hosseinzadeh}, {Bostroem}, {Dgany}, {Farah}, {Faris}, {Padilla-Gonzalez}, {Pellegrino}, \& {Andrews}}]{Newsome2024}
{Newsome}, M., {Arcavi}, I., {Howell}, D.~A., {et~al.} 2024, \apj, 977, 258, \dodoi{10.3847/1538-4357/ad8a69}

\bibitem[{{Nicholl} {et~al.}(2020){Nicholl}, {Wevers}, {Oates}, {Alexander}, {Leloudas}, {Onori}, {Jerkstrand}, {Gomez}, {Campana}, {Arcavi}, {Charalampopoulos}, {Gromadzki}, {Ihanec}, {Jonker}, {Lawrence}, {Mandel}, {Schulze}, {Short}, {Burke}, {McCully}, {Hiramatsu}, {Howell}, {Pellegrino}, {Abbot}, {Anderson}, {Berger}, {Blanchard}, {Cannizzaro}, {Chen}, {Dennefeld}, {Galbany}, {Gonz{\'a}lez-Gait{\'a}n}, {Hosseinzadeh}, {Inserra}, {Irani}, {Kuin}, {M{\"u}ller-Bravo}, {Pineda}, {Ross}, {Roy}, {Smartt}, {Smith}, {Tucker}, {Wyrzykowski}, \& {Young}}]{Nicholl2020}
{Nicholl}, M., {Wevers}, T., {Oates}, S.~R., {et~al.} 2020, \mnras, 499, 482, \dodoi{10.1093/mnras/staa2824}

\bibitem[{{Nicholl} {et~al.}(2024){Nicholl}, {Pasham}, {Mummery}, {Guolo}, {Gendreau}, {Dewangan}, {Ferrara}, {Remillard}, {Bonnerot}, {Chakraborty}, {Hajela}, {Dhillon}, {Gillan}, {Greenwood}, {Huber}, {Janiuk}, {Salvesen}, {van Velzen}, {Aamer}, {Alexander}, {Angus}, {Arzoumanian}, {Auchettl}, {Berger}, {de Boer}, {Cendes}, {Chambers}, {Chen}, {Chornock}, {Fulton}, {Gao}, {Gillanders}, {Gomez}, {Gompertz}, {Fabian}, {Herman}, {Ingram}, {Kara}, {Laskar}, {Lawrence}, {Lin}, {Lowe}, {Magnier}, {Margutti}, {McGee}, {Minguez}, {Moore}, {Nathan}, {Oates}, {Patra}, {Ramsden}, {Ravi}, {Ridley}, {Sheng}, {Smartt}, {Smith}, {Srivastav}, {Stein}, {Stevance}, {Turner}, {Wainscoat}, {Weston}, {Wevers}, \& {Young}}]{Nicholl2024Natur}
{Nicholl}, M., {Pasham}, D.~R., {Mummery}, A., {et~al.} 2024, \nat, 634, 804, \dodoi{10.1038/s41586-024-08023-6}

\bibitem[{{Pan} {et~al.}(2021){Pan}, {Lyu}, \& {Yang}}]{Pan2021b}
{Pan}, Z., {Lyu}, Z., \& {Yang}, H. 2021, \prd, 104, 063007, \dodoi{10.1103/PhysRevD.104.063007}

\bibitem[{{Pan} \& {Yang}(2021)}]{Pan2021prd}
{Pan}, Z., \& {Yang}, H. 2021, \prd, 103, 103018, \dodoi{10.1103/PhysRevD.103.103018}

\bibitem[{{Panagiotou} {et~al.}(2023){Panagiotou}, {De}, {Masterson}, {Kara}, {Calzadilla}, {Eilers}, {Frostig}, {Karambelkar}, {Kasliwal}, {Lourie}, \& et~al.}]{Panagiotou2023}
{Panagiotou}, C., {De}, K., {Masterson}, M., {et~al.} 2023, \apjl, 948, L5, \dodoi{10.3847/2041-8213/acc02f}

\bibitem[{{Quintin} {et~al.}(2023){Quintin}, {Webb}, {Guillot}, {Miniutti}, {Kammoun}, {Giustini}, {Arcodia}, {Soucail}, {Clerc}, {Amato}, \& {Markwardt}}]{Quintin2023}
{Quintin}, E., {Webb}, N.~A., {Guillot}, S., {et~al.} 2023, \aap, 675, A152, \dodoi{10.1051/0004-6361/202346440}

\bibitem[{{S{\'a}nchez-S{\'a}ez} {et~al.}(2024){S{\'a}nchez-S{\'a}ez}, {Hern{\'a}ndez-Garc{\'\i}a}, {Bernal}, {Bayo}, {Calistro Rivera}, {Bauer}, {Ricci}, {Merloni}, {Graham}, {Cartier}, \& et~al.}]{Sanchez2024}
{S{\'a}nchez-S{\'a}ez}, P., {Hern{\'a}ndez-Garc{\'\i}a}, L., {Bernal}, S., {et~al.} 2024, \aap, 688, A157, \dodoi{10.1051/0004-6361/202347957}

\bibitem[{{S{\'a}nchez-S{\'a}ez} {et~al.}(2026){S{\'a}nchez-S{\'a}ez}, {Masterson}, {Hern{\'a}ndez-Garc{\'\i}a}, {Arcodia}, {Ar{\'e}valo}, {{\'A}vila-Vera}, {Bauer}, {Chakraborty}, {Cuadra}, {Lira}, \& et~al.}]{SanchezSaez2026}
{S{\'a}nchez-S{\'a}ez}, P., {Masterson}, M., {Hern{\'a}ndez-Garc{\'\i}a}, L., {et~al.} 2026, arXiv e-prints, arXiv:2607.00921, \dodoi{10.48550/arXiv.2607.00921}

\bibitem[{{Schlafly} \& {Finkbeiner}(2011)}]{Schlafly2011}
{Schlafly}, E.~F., \& {Finkbeiner}, D.~P. 2011, \apj, 737, 103, \dodoi{10.1088/0004-637X/737/2/103}

\bibitem[{{Sheng} {et~al.}(2021){Sheng}, {Wang}, {Ferland}, {Shu}, {Yang}, {Jiang}, \& {Chen}}]{Sheng2021}
{Sheng}, Z., {Wang}, T., {Ferland}, G., {et~al.} 2021, \apjl, 920, L25, \dodoi{10.3847/2041-8213/ac2251}

\bibitem[{{Shingles} {et~al.}(2021){Shingles}, {Smith}, {Young}, {Smartt}, {Tonry}, {Denneau}, {Heinze}, {Weiland}, {Flewelling}, {Stalder}, {Clocchiatti}, {F{\"o}rster}, {Pignata}, {Rest}, {Anderson}, {Stubbs}, \& {Erasmus}}]{atlas}
{Shingles}, L., {Smith}, K.~W., {Young}, D.~R., {et~al.} 2021, Transient Name Server AstroNote, 7, 1

\bibitem[{{Short} {et~al.}(2023){Short}, {Lawrence}, {Nicholl}, {Ward}, {Reynolds}, {Mattila}, {Yin}, {Arcavi}, {Carnall}, {Charalampopoulos}, {Gromadzki}, {Jonker}, {Kim}, {Leloudas}, {Mandel}, {Onori}, {Pursiainen}, {Schulze}, {Villforth}, \& {Wevers}}]{Short2023}
{Short}, P., {Lawrence}, A., {Nicholl}, M., {et~al.} 2023, \mnras, 525, 1568, \dodoi{10.1093/mnras/stad2270}

\bibitem[{{Shu} {et~al.}(2018){Shu}, {Wang}, {Dou}, {Jiang}, {Wang}, \& {Wang}}]{Shu2018}
{Shu}, X.~W., {Wang}, S.~S., {Dou}, L.~M., {et~al.} 2018, \apjl, 857, L16, \dodoi{10.3847/2041-8213/aaba17}

\bibitem[{{van Velzen} {et~al.}(2016){van Velzen}, {Mendez}, {Krolik}, \& {Gorjian}}]{vV2016}
{van Velzen}, S., {Mendez}, A.~J., {Krolik}, J.~H., \& {Gorjian}, V. 2016, \apj, 829, 19, \dodoi{10.3847/0004-637X/829/1/19}

\bibitem[{{van Velzen} {et~al.}(2021){van Velzen}, {Pasham}, {Komossa}, {Yan}, \& {Kara}}]{vV2021}
{van Velzen}, S., {Pasham}, D.~R., {Komossa}, S., {Yan}, L., \& {Kara}, E.~A. 2021, \ssr, 217, 63, \dodoi{10.1007/s11214-021-00835-6}

\bibitem[{{Wang} {et~al.}(2023){Wang}, {Liu}, {Cai}, {Geng}, {Fang}, {He}, {Jiang}, {Jiang}, {Kong}, {Li}, {Li}, {Luo}, {Pan}, {Wu}, {Yang}, {Yu}, {Zheng}, {Zhu}, {Cai}, {Chen}, {Chen}, {Dai}, {Fan}, {Fan}, {Fang}, {He}, {Hu}, {Hu}, {Jin}, {Jiang}, {Li}, {Li}, {Li}, {Liang}, {Lin}, {Liu}, {Liu}, {Liu}, {Liu}, {Liu}, {Lou}, {Qu}, {Sheng}, {Shi}, {Shu}, {Su}, {Sun}, {Wang}, {Wang}, {Wang}, {Wang}, {Wei}, {Wei}, {Xue}, {Yan}, {Yang}, {Yuan}, {Yuan}, {Zhang}, {Zhang}, {Zhao}, \& {Zhao}}]{Wang2023WFST}
{Wang}, T., {Liu}, G., {Cai}, Z., {et~al.} 2023, Science China Physics, Mechanics, and Astronomy, 66, 109512, \dodoi{10.1007/s11433-023-2197-5}

\bibitem[{{Wevers} {et~al.}(2026){Wevers}, {Chakraborty}, {Quintin}, {Zaja{\v{c}}ek}, \& {Giustini}}]{Wevers2026}
{Wevers}, T., {Chakraborty}, J., {Quintin}, E., {Zaja{\v{c}}ek}, M., \& {Giustini}, M. 2026, arXiv e-prints, arXiv:2607.15359, \dodoi{10.48550/arXiv.2607.15359}

\bibitem[{{Wevers} \& {French}(2024)}]{Wevers2024-TDE}
{Wevers}, T., \& {French}, K.~D. 2024, \apjl, 969, L17, \dodoi{10.3847/2041-8213/ad5725}

\bibitem[{{Wevers} {et~al.}(2022){Wevers}, {Pasham}, {Jalan}, {Rakshit}, \& {Arcodia}}]{Wevers2022}
{Wevers}, T., {Pasham}, D.~R., {Jalan}, P., {Rakshit}, S., \& {Arcodia}, R. 2022, \aap, 659, L2, \dodoi{10.1051/0004-6361/202243143}

\bibitem[{{Wevers} {et~al.}(2024){Wevers}, {French}, {Zabludoff}, {Fischer}, {Rowlands}, {Guolo}, {Dalla Barba}, {Arcodia}, {Berton}, {Bian}, {Linial}, {Miniutti}, \& {Pasham}}]{Wevers2024-QPE}
{Wevers}, T., {French}, K.~D., {Zabludoff}, A.~I., {et~al.} 2024, \apjl, 970, L23, \dodoi{10.3847/2041-8213/ad5f1b}

\bibitem[{{Witzany} {et~al.}(2026){Witzany}, {Franchini}, {Bonetti}, \& {Broggi}}]{Witzany2026}
{Witzany}, V., {Franchini}, A., {Bonetti}, M., \& {Broggi}, L. 2026, arXiv e-prints, arXiv:2607.15360, \dodoi{10.48550/arXiv.2607.15360}

\bibitem[{{Wright} {et~al.}(2010){Wright}, {Eisenhardt}, {Mainzer}, {Ressler}, {Cutri}, {Jarrett}, {Kirkpatrick}, {Padgett}, {McMillan}, {Skrutskie}, {Stanford}, {Cohen}, {Walker}, {Mather}, {Leisawitz}, {Gautier}, {McLean}, {Benford}, {Lonsdale}, {Blain}, {Mendez}, {Irace}, {Duval}, {Liu}, {Royer}, {Heinrichsen}, {Howard}, {Shannon}, {Kendall}, {Walsh}, {Larsen}, {Cardon}, {Schick}, {Schwalm}, {Abid}, {Fabinsky}, {Naes}, \& {Tsai}}]{Wright2010}
{Wright}, E.~L., {Eisenhardt}, P. R.~M., {Mainzer}, A.~K., {et~al.} 2010, \aj, 140, 1868, \dodoi{10.1088/0004-6256/140/6/1868}

\bibitem[{{Wu} {et~al.}(2025){Wu}, {Jiang}, {Zhu}, {Luo}, {Dou}, \& {Wang}}]{Wu2025}
{Wu}, M., {Jiang}, N., {Zhu}, J., {et~al.} 2025, \apjl, 988, L77, \dodoi{10.3847/2041-8213/adf229}

\bibitem[{{Wu} {et~al.}(2026){Wu}, {Shu}, {Sun}, {Jiang}, {Zhu}, \& {Zhang}}]{Wu2026}
{Wu}, T., {Shu}, X., {Sun}, L., {et~al.} 2026, arXiv e-prints, arXiv:2608.01931.
\newblock \doarXiv{2608.01931}

\bibitem[{{Xian} {et~al.}(2021){Xian}, {Zhang}, {Dou}, {He}, \& {Shu}}]{Xian2021}
{Xian}, J., {Zhang}, F., {Dou}, L., {He}, J., \& {Shu}, X. 2021, \apjl, 921, L32, \dodoi{10.3847/2041-8213/ac31aa}

\bibitem[{{Xiong} {et~al.}(2025){Xiong}, {Jiang}, {Pan}, {Hao}, \& {Li}}]{Xiong2025}
{Xiong}, Y., {Jiang}, N., {Pan}, Z., {Hao}, L., \& {Li}, Z. 2025, arXiv e-prints, arXiv:2503.19722.
\newblock \doarXiv{2503.19722}

\bibitem[{{Yao} {et~al.}(2023){Yao}, {Ravi}, {Gezari}, {van Velzen}, {Lu}, {Schulze}, {Somalwar}, {Kulkarni}, {Hammerstein}, {Nicholl}, {Graham}, {Perley}, {Cenko}, {Stein}, {Ricarte}, {Chadayammuri}, {Quataert}, {Bellm}, {Bloom}, {Dekany}, {Drake}, {Groom}, {Mahabal}, {Prince}, {Riddle}, {Rusholme}, {Sharma}, {Sollerman}, \& {Yan}}]{Yao2023}
{Yao}, Y., {Ravi}, V., {Gezari}, S., {et~al.} 2023, \apjl, 955, L6, \dodoi{10.3847/2041-8213/acf216}

\bibitem[{{Yi} {et~al.}(2025){Yi}, {Zhao}, {Xu}, {Wu}, {Stratta}, {Dall'Osso}, {Xu}, {Santangelo}, {Zane}, {Zhang}, \& et~al.}]{Yi2025eXTP}
{Yi}, S.-X., {Zhao}, W., {Xu}, R.-X., {et~al.} 2025, Science China Physics, Mechanics, and Astronomy, 68, 119506, \dodoi{10.1007/s11433-025-2782-2}

\bibitem[{{Yuan} {et~al.}(2025){Yuan}, {Dai}, {Feng}, {Jin}, {Jonker}, {Kuulkers}, {Liu}, {Nandra}, {O'Brien}, {Piro}, {Rau}, {Rea}, {Sanders}, {Tao}, {Wang}, {Wu}, {Zhang}, {Zhang}, {Ai}, {Buchner}, {Bulbul}, {Chen}, {Chen}, {Chen}, {Chen}, {Coleiro}, {Coti Zelati}, {Dai}, {Fan}, {Fan}, {Friedrich}, {Gao}, {Ge}, {Ge}, {Geng}, {Ghirlanda}, {Gianfagna}, {Gou}, {Guillot}, {Hou}, {Hu}, {Huang}, {Ji}, {Jia}, {Komossa}, {Kong}, {Lan}, {Li}, {Li}, {Li}, {Li}, {Li}, {Li}, {Ling}, {Liu}, {Liu}, {Liu}, {Liu}, {Luo}, {Ma}, {Maggi}, {Maitra}, {Marino}, {Chi-Yung Ng}, {Pan}, {Rukdee}, {Soria}, {Sun}, {Tam}, {Linesh Thakur}, {Tian}, {Troja}, {Wang}, {Wang}, {Wang}, {Wei}, {Wen}, {Wu}, {Wu}, {Xiao}, {Xu}, {Xu}, {Xu}, {Xu}, {Yang}, {You}, {Yu}, {Yu}, {Zhang}, {Zhang}, {Zhang}, {Zhang}, {Zhang}, {Zhang}, {Zhou}, \& {Zou}}]{Yuan2025EP}
{Yuan}, W., {Dai}, L., {Feng}, H., {et~al.} 2025, arXiv e-prints, arXiv:2501.07362, \dodoi{10.48550/arXiv.2501.07362}

\bibitem[{Zhou {et~al.}(2024{\natexlab{a}})Zhou, Huang, Guo, Li, \& Pan}]{Zhou2024a}
Zhou, C., Huang, L., Guo, K., Li, Y.-P., \& Pan, Z. 2024{\natexlab{a}}, Phys. Rev. D, 109, 103031, \dodoi{10.1103/PhysRevD.109.103031}

\bibitem[{{Zhou} {et~al.}(2025){Zhou}, {Pan}, {Jiang}, \& {Zhao}}]{Zhou2025}
{Zhou}, C., {Pan}, Z., {Jiang}, N., \& {Zhao}, W. 2025, \mnras, 543, 1816, \dodoi{10.1093/mnras/staf1580}

\bibitem[{Zhou {et~al.}(2025)Zhou, Zeng, \& Pan}]{Zhou:2024vwj}
Zhou, C., Zeng, Y., \& Pan, Z. 2025, Astrophys. J., 985, 242, \dodoi{10.3847/1538-4357/adcee2}

\bibitem[{Zhou {et~al.}(2024{\natexlab{b}})Zhou, Zhong, Zeng, Huang, \& Pan}]{Zhou2024b}
Zhou, C., Zhong, B., Zeng, Y., Huang, L., \& Pan, Z. 2024{\natexlab{b}}, Phys. Rev. D, 110, 083019, \dodoi{10.1103/PhysRevD.110.083019}

\bibitem[{{Zhu} {et~al.}(2025){Zhu}, {Jiang}, {Wang}, {Wang}, {Sun}, {Zhong}, {Yao}, {Chornock}, {Dai}, {Lyu}, {Shu}, {Fremling}, {Hammerstein}, {Huang}, {Li}, \& {You}}]{Zhu2025}
{Zhu}, J., {Jiang}, N., {Wang}, Y., {et~al.} 2025, \apjl, 994, L16, \dodoi{10.3847/2041-8213/ae19ea}

\bibitem[{{Zhu} {et~al.}(2026){Zhu}, {Xu}, {Jiang}, {Jiang}, {Wang}, {Yao}, {Chornock}, {Hammerstein}, {Wang}, {Cai}, {Huang}, {Li}, {Wu}, {Jin}, {Lin}, {Lyu}, {Meng}, {Wu}, {Liu}, {Zhao}, {Jia}, {Wang}, {Fan}, {Kong}, {Li}, {Liang}, {Tang}, {Wang}, {Wang}, {Xue}, {Yang}, {Zhang}, {Zhao}, \& {Zhu}}]{Zhu2026}
{Zhu}, J., {Xu}, Z., {Jiang}, N., {et~al.} 2026, \apjl, 1004, L10, \dodoi{10.3847/2041-8213/ae710d}

\end{thebibliography}
\bibliographystyle{aasjournal}

\end{document}